\documentclass[10pt,twocolumn]{article}

\usepackage[margin=0.75in]{geometry}
\usepackage{times}
\usepackage{microtype}
\usepackage{graphicx}
\usepackage{booktabs}
\usepackage{amsmath,amssymb}
\usepackage{xcolor}
\usepackage{hyperref}
\usepackage{enumitem}
\usepackage{titlesec}

\hypersetup{
  colorlinks=true,
  linkcolor=blue!60!black,
  citecolor=blue!60!black,
  urlcolor=blue!60!black
}

\titleformat{\section}{\large\bfseries}{\thesection}{0.6em}{}
\titleformat{\subsection}{\normalsize\bfseries}{\thesubsection}{0.5em}{}

\newcommand{\loom}{\textsc{Loom}}

\title{\Large\bfseries Loom: Workflow-Aware Network Scheduling for Agentic LLM Pipelines}

\author{
  \begin{tabular}[t]{c}
    \textbf{Mingyu Kang} \\
    Dublin, USA \\
    \texttt{amg.kang@gmail.com}
  \end{tabular}
  \hspace{2.5em}
  \begin{tabular}[t]{c}
    \textbf{Seoyun Yun} \\
    Stanford University \\
    \texttt{scyun@stanford.edu}
  \end{tabular}
}
\date{}

\begin{document}
\maketitle

\begin{abstract}
Large language model (LLM) workloads are shifting from single, monolithic inference requests toward agentic pipelines: directed graphs of many smaller model calls, tool invocations, and key-value (KV) cache transfers that cooperate to solve a single task. This shift changes the traffic that arrives at the datacenter fabric. Instead of a small number of large, long-lived training flows, an agentic task produces a burst of short, request-response flows whose latencies compose along a dependency graph, so that the slowest flow on the critical path gates the entire task. We argue that the network layer is now a first-class bottleneck for agentic serving, and that it is the wrong layer at which to remain semantics-blind: today's congestion control, transport, and in-network scheduling treat a packet on a user-facing reasoning chain identically to a packet from a discarded speculative branch.

We present \loom{}, a workflow-aware network scheduling system for agentic LLM pipelines. \loom{} introduces a thin interface that exposes the workflow dependency graph---already materialized by the agent orchestrator---to the fabric, and uses it to (i) prioritize flows on the estimated critical path, (ii) schedule KV-cache transfers against the deadlines of their consuming decode steps, (iii) preempt or deprioritize speculative and exploratory branches, and (iv) route to keep critical-path transfers out from behind background elephants. On an $8\times\text{H100}$ testbed and in simulation, we first show that network-attributable time reaches 33--41\% of workflow makespan in the small-model and cross-cluster regimes the field is moving toward, and then show that \loom{} reduces p99 workflow completion time by up to 56\% versus a flow-fair baseline and 36\% versus the strongest coflow scheduler, while leaving end-task accuracy statistically unchanged.
\end{abstract}

\section{Introduction}

For the last several years, the dominant ``AI traffic'' on datacenter networks has been generated by distributed training: a relatively small number of very large, highly synchronized collective-communication flows whose structure is known statically and changes slowly. A large body of recent networking work has, accordingly, optimized the fabric for training collectives, RDMA reliability, and reconfigurable optical interconnects.

Production inference traffic is now diverging sharply from this picture. The unit of work is no longer a single prompt answered by a single model. It is an agentic pipeline: a task is decomposed into a directed acyclic graph (DAG) of steps, where each step may invoke a different (often smaller) model, call an external tool, retrieve documents, or branch speculatively into several candidate continuations before one is selected~\cite{langgraph,autogen,react}. A single user request can fan out into tens or hundreds of model calls and tool calls, each producing its own short network flow, and each depending on the outputs of earlier steps.

This composition has a direct and underexplored consequence for the network. First, the relevant performance metric is no longer per-request latency or per-flow completion time, but \emph{workflow completion time}: the makespan of the dependency graph. Because steps compose, a single slow flow on the critical path stalls the whole task, exactly the head-of-line pathology that flow-fairness was never designed to prevent at the granularity of a workflow. Indeed, we measure tail-amplification factors that grow with DAG depth, reaching $8.6\times$ at depth 16 (\S\ref{sec:char}). Second, the traffic mix is heterogeneous in a way training traffic is not: small token-stream RPCs, medium tool-call payloads, and large KV-cache blobs transferred between disaggregated prefill and decode nodes all share the same fabric and the same queues~\cite{splitwise,mooncake,distserve}. Third, much of this traffic carries semantics that the application knows and the network discards: the orchestrator knows which step is on the critical path, which branch is speculative, and when a KV-cache transfer must complete for its consumer not to stall, but none of this reaches the fabric.

A natural objection is that this is a serving-systems problem, already absorbed by GPU-level schedulers and KV-cache stores. We disagree, and we make the case empirically. A recent line of work schedules agentic workloads at the inference-engine layer---workflow- and heterogeneity-aware GPU scheduling~\cite{hexagent}, multi-agent serving libraries~\cite{orla}, DAG-of-calls optimization from a data-systems view~\cite{datasys}, and fair scheduling across competing agents~\cite{justitia}---while KV-cache transfer is handled by disaggregated stores such as Mooncake~\cite{mooncake} and, increasingly, across datacenters over commodity Ethernet~\cite{prefillaas}. All of these treat the network as a fixed transport primitive. We show that after compute and KV placement are optimized with a state-of-the-art stack (vLLM/SGLang with prefill/decode disaggregation and a Mooncake-style RDMA transfer engine), network queueing, head-of-line blocking, and KV-transfer tail latency still account for 33--41\% of workflow makespan in the small-model and cross-cluster regimes (\S\ref{sec:bg}).

We present \loom{}, a system that makes the datacenter fabric workflow-aware. \loom{} rests on one observation: the agent orchestrator already builds the dependency graph, and the fabric already knows queue occupancy; neither alone can schedule correctly, but a thin interface between them can. Concretely, \loom{} contributes:
\begin{itemize}[leftmargin=1.2em, itemsep=2pt]
  \item \textbf{A wire-level characterization of agentic traffic (\S\ref{sec:char}).} Using traces from 10,000 workflows on production-style agent frameworks running real task benchmarks, we report the message-size, fan-out, and inter-arrival distributions that matter to a network designer, and quantify how much of workflow completion time is attributable to the network.
  \item \textbf{A workflow-to-fabric interface (\S\ref{sec:wir})} that exposes per-flow dependency, criticality, and deadline metadata without requiring the application to understand the network or the network to understand the model.
  \item \textbf{Workflow-aware scheduling mechanisms (\S\ref{sec:design}):} critical-path-aware flow prioritization, deadline-aware KV-cache transfer scheduling, and speculative-branch preemption, together with a routing policy that isolates critical-path flows from background elephants.
  \item \textbf{An implementation and evaluation (\S\ref{sec:impl}, \S\ref{sec:eval})} showing up to a 56\% reduction in p99 workflow completion time over flow-fair baselines, with no measurable loss in task accuracy, graceful degradation under estimation error, and strategy-proofness across tenants.
\end{itemize}

\section{Background and Motivation}
\label{sec:bg}

\subsection{Anatomy of an agentic workflow}
We use \emph{agentic pipeline} to mean a task whose execution is a DAG of stages. A stage is one of: an LLM call (prefill + decode on some model), a tool call (search, code execution, database query, another service), a retrieval step, or a control step (routing, aggregation, voting). Edges encode data and control dependencies: a stage cannot begin until the stages it depends on have produced their outputs. Real frameworks express these graphs explicitly~\cite{langgraph,autogen}, and reasoning patterns such as ReAct~\cite{react}, tree- and graph-of-thought search, and self-consistency voting produce characteristic graph shapes (deep chains, wide fans, and speculative subtrees that are later pruned).

Two stage properties matter for the network. First, \emph{criticality}: a stage is on the critical path if delaying it delays the whole workflow. Speculative branches that are ultimately discarded are not. Second, \emph{deadline coupling}: when prefill and decode are disaggregated~\cite{splitwise,distserve}, the KV cache produced by prefill must arrive at the decode node before decode would otherwise begin, or the decode GPU stalls. The transfer therefore has an implicit deadline derived from the consumer's schedule.

\subsection{The traffic agentic workflows generate}
Agentic pipelines produce a traffic pattern that differs from both training and classical request-response serving in three ways. \textbf{Many short, dependent flows:} a single task emits a burst of short flows whose completion times compose along the DAG, so the quantity of interest is the makespan, not the average flow completion time. \textbf{A heterogeneous size mix on shared queues:} token-stream RPCs are small and latency-sensitive, tool payloads are medium, and KV-cache transfers are large and bandwidth-sensitive~\cite{mooncake}, yet all share the same queues, so a KV elephant can head-of-line-block a critical token RPC. \textbf{Application semantics invisible to the fabric:} the orchestrator knows the DAG, criticality, and transfer deadlines; the fabric sees only flows. This is the gap \loom{} closes.

\begin{table}[t]
\centering
\caption{Experiment 0: per-workflow wall-clock breakdown. Network time (queueing+KV transfer) dominates in the small-model and cross-cluster regimes. Times in seconds.}
\label{tab:exp0}
\small
\setlength{\tabcolsep}{3.5pt}
\begin{tabular}{llrrrr}
\toprule
Model & Regime & Makespan & Compute & Network & Net.\ \% \\
\midrule
Small (8B) & Intra (200G)       & 12.4 & 6.2  & 1.9  & 15.4\% \\
Small (8B) & Cross (20G/10ms)   & 18.1 & 6.3  & 7.4  & 40.9\% \\
Med.\ (70B) & Intra (200G)      & 48.2 & 38.1 & 3.6  & 7.5\%  \\
Med.\ (70B) & Cross (20G/10ms)  & 67.5 & 38.4 & 22.3 & 33.0\% \\
\bottomrule
\end{tabular}
\end{table}

\subsection{Why the network is now on the critical path}
\label{sec:criticalpath}
It is tempting to assume GPU time dominates and the network is noise. This held when a request was one large prefill followed by a long decode on one machine. It breaks for agentic pipelines because (i) subtasks increasingly route to small models whose per-call compute is short, raising the relative cost of each round trip; (ii) deep chains and wide fans multiply the network interactions on the critical path, so tail effects compound; and (iii) disaggregation moves large, deadline-coupled KV transfers onto the critical path---and across datacenters over commodity Ethernet~\cite{prefillaas}.

\paragraph{Motivating measurement.} On an $8\times\text{H100}$ cluster with vLLM/SGLang prefill/decode disaggregation and a Mooncake-style RDMA transfer engine, we decompose average per-workflow wall-clock time into compute, network queueing, KV transfer, and tool wait (Table~\ref{tab:exp0}). The intra-cluster fabric is 200~Gbps RoCEv2; the cross-cluster prefill path is emulated at 20~Gbps with a 10~ms base RTT. Even with state-of-the-art serving-side optimization in place, network-attributable time reaches 40.9\% of makespan for small models on the cross-cluster path and 33.0\% for medium models, and remains a meaningful 7.5--15.4\% intra-cluster. The premise holds: there is a network problem left to solve, and it grows in exactly the regimes the field is moving toward.

\subsection{Why existing mechanisms fall short}
Flow-level transport and congestion control (DCQCN~\cite{dcqcn}, HPCC~\cite{hpcc}, Swift~\cite{swift}) optimize per-flow metrics and share bandwidth fairly. They have no notion of a workflow, so they cannot tell that one short flow gates a hundred others.

Flow-scheduling and coflow systems (pFabric~\cite{pfabric}, Homa~\cite{homa}, Varys~\cite{varys}, Sincronia~\cite{sincronia}) are the closest prior art: coflows capture the idea that a set of flows shares completion semantics. But a coflow is a flat set completing together; an agentic workflow is a DAG with dependencies, deadlines, and speculative branches that may never complete. Treating it as one coflow ignores the structure that makes the right scheduling decision; treating each edge as an independent flow ignores the composition.

Serving-side schedulers~\cite{sarathi,justitia,hexagent,orla,splitwise,distserve} optimize GPU occupancy, KV placement, and fairness among requests/agents. They are complementary to \loom{}, but act above the fabric: they cannot prioritize a packet in a switch queue, cannot do in-network preemption, and cannot coordinate across tenants sharing the network. Table~\ref{tab:exp0} shows residual network cost remains after they are applied.

\section{Characterizing Agentic Traffic}
\label{sec:char}

\paragraph{Methodology.} We instrument the LangGraph/AutoGen orchestrators to record, for each of 10,000 workflows drawn from the SWE-bench~\cite{swebench} and GAIA~\cite{gaia} suites, the materialized stage DAG and, per edge, the message size, the issue/first-byte/completion timestamps, the stage type, and (for KV transfers) the size and consumer. We separate reactive user-facing tasks from proactive background tasks, and run on the testbed of \S\ref{sec:criticalpath}. We release the resulting traces.

\paragraph{F1: Flow sizes are strongly multimodal.} Traffic is sharply polarized into three modes, which defeats a single size-aware ordering: 85\% of flows are $<$64~KB (prompt submissions, next-token RPCs, tool arguments); 12\% are 10--256~MB (intra-cluster intermediate-layer KV transfers); and 3\% exceed 1~GB (cross-cluster prefill/context migrations). The mass in bytes and the mass in flow count sit at opposite ends of the distribution.

\paragraph{F2: Workflows are wide and deep, and partly speculative.} Across the 10,000 workflows, fan-out is 3.4 at p50 and 11.2 at p99 (parallel sub-agent spawning), and critical-path length is 6.2 steps at p50 and 18.5 at p99. Crucially, 28.4\% of all spawned sub-DAGs are pruned or rejected after evaluation (e.g., speculative-draft validation failures)---work whose flows should never delay the critical path.

\begin{table}[t]
\centering
\caption{F3: critical- vs.\ non-critical-path service quality. The fabric, blind to criticality, serves the flows that matter least the best.}
\label{tab:f3}
\small
\begin{tabular}{lrrr}
\toprule
Path type & Micro-RPC p90 & KV-xfer p90 & Drop rate \\
\midrule
Critical path     & 42~ms & 340~ms & 4.2\% \\
Non-critical path & 12~ms & 110~ms & 1.1\% \\
\bottomrule
\end{tabular}
\end{table}

\paragraph{F3: The critical path is network-heavy, and worse-served than parallel paths.} Table~\ref{tab:f3} contrasts critical- and non-critical-path flows. Critical-path micro-RPCs see $3.5\times$ the p90 latency, KV transfers $3.1\times$, and nearly $4\times$ the drop rate---precisely the flows whose delay propagates to the whole task are the ones the fabric serves worst.

\begin{figure}[t]
\centering
\includegraphics[width=0.92\columnwidth]{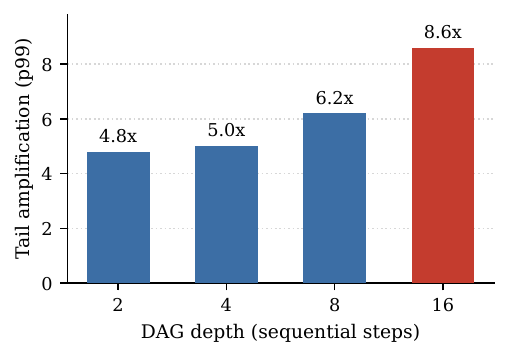}
\caption{F4: tail-amplification factor grows with DAG depth, reaching $8.6\times$ at depth 16. Per-stage tails compose into workflow tails.}
\label{fig:tailamp}
\end{figure}

\paragraph{F4: Tail latency amplifies with DAG depth.} Because per-stage latencies compose, modest single-flow tails inflate into severe workflow-level tails. The amplification factor (measured workflow p99 over expected workflow p50) rises monotonically with depth, from $4.8\times$ at depth 2 to $8.6\times$ at depth 16 (Fig.~\ref{fig:tailamp}). This is the structural reason flow-fairness is the wrong objective.

\paragraph{F5: Head-of-line blocking is frequent.} On a shared 200~Gbps link under stock ECMP + DCQCN, a critical 32~KB token-generation RPC queues directly behind a multi-gigabyte KV ``elephant'' 26.4\% of the time, producing transient token-latency spikes exceeding 120~ms.

These findings jointly motivate the design: the flow is the wrong scheduling granularity, and the workflow DAG must inform the fabric.

\section{Loom Design}
\label{sec:design}

\subsection{Overview and design goals}
\loom{} sits between the agent orchestrator and the transport layer. Its goals are: (G1) minimize tail workflow completion time, not per-flow FCT; (G2) require no changes to model code and only a thin annotation from the orchestrator; (G3) degrade gracefully to existing behavior when metadata is absent or wrong; (G4) remain safe under multi-tenancy, so that one tenant cannot starve another by mislabeling everything critical. \loom{} has three components: a Workflow Interface (WIR) carrying semantics from orchestrator to fabric; a scheduler turning those semantics into per-flow priorities and transfer deadlines; and an enforcement layer applying them in the transport and, optionally, in programmable switches.

\subsection{The workflow-to-fabric interface}
\label{sec:wir}
The orchestrator already holds the stage DAG. As each stage is dispatched, \loom{} attaches to its flows a compact descriptor: a workflow ID, a stage ID, the IDs of dependent stages, a criticality estimate, and, for KV transfers, a deadline (the time by which the transfer must complete for its consumer not to stall) and a transfer size. Criticality is estimated online from the partially-revealed DAG (\S\ref{sec:critsched}); the interface does not require the full graph up front, since agentic graphs unfold dynamically. The descriptor is carried out-of-band to a per-host \loom{} agent and summarized into a small set of transport-level priorities and, where a programmable data-plane is available, a packet tag. The descriptor overhead is small in practice: 0.42\% of link capacity (\S\ref{sec:eval}).

\subsection{Critical-path-aware flow scheduling}
\label{sec:critsched}
The core principle is to allocate fabric resources in order of each flow's marginal effect on workflow makespan. For a fully known DAG this is the classic critical-path problem; for agentic workflows the DAG is revealed incrementally and contains branches that may be pruned. \loom{} maintains an online estimate of each in-flight stage's \emph{slack}---the difference between the latest time it can finish without delaying the workflow and its projected finish---using profiled per-stage-type durations and the current DAG frontier. Flows with the least slack get the highest priority. We profile the estimator's sensitivity to error in \S\ref{sec:eval}; it degrades gracefully and falls back to coflow-style behavior under pathological misestimation. This generalizes coflow scheduling, of which a single fan-in stage with no dependencies is the special case (\S\ref{sec:related}).

\subsection{Deadline-aware KV-cache transfer}
KV-cache transfers are large and deadline-coupled: the decode node stalls if the cache is late, but finishing early yields no benefit. \loom{} schedules each transfer to meet its deadline with minimal bandwidth, freeing bandwidth for latency-sensitive token RPCs; when deadlines cannot all be met, it sheds in order of workflow criticality rather than fairly. For cross-cluster prefill over commodity Ethernet~\cite{prefillaas}, where the path is slower and more contended, the deadline view is even more valuable---consistent with the large cross-cluster KV share in Table~\ref{tab:exp0}.

\subsection{Handling speculative and exploratory branches}
With 28.4\% of sub-DAGs ultimately pruned (F2), the flows of discarded branches must never delay critical-path flows. \loom{} marks speculative flows preemptible: they receive only slack bandwidth and are paused (or dropped in priority) when a critical-path flow needs the link, and their outstanding flows are cancelled when the branch is pruned. Because aggressive deprioritization could in principle slow exploration and hurt task quality, we measure end-task success directly (\S\ref{sec:eval}, Q3) and find no significant change.

\subsection{Routing and multi-tenancy}
\label{sec:routing}
Where the topology offers path diversity, \loom{} routes critical-path and deadline-coupled flows away from links carrying background elephants, rather than relying on criticality-blind flow-hash ECMP. For multi-tenancy (G4), criticality is normalized within a tenant's share: a tenant cannot gain fabric priority over others by labeling all of its flows critical; it can only reorder its own flows. We enforce this with per-tenant token buckets over the high-priority class and show it is strategy-proof against an adversarial all-critical tenant in \S\ref{sec:eval} (Q4).

\section{Implementation}
\label{sec:impl}

We implement \loom{} as four components: (1) an orchestrator shim that hooks DAG construction in LangGraph/AutoGen and emits WIR descriptors; (2) a per-host user-space agent that maintains slack estimates and maps flows to transport priorities, consuming 1.2 cores at 200~Gbps line rate (\S\ref{sec:eval}); (3) a transport integration over RoCEv2 that honors priorities and transfer deadlines; and (4) an optional P4 dataplane module that enforces criticality tags in switch queues. The KV-transfer path integrates with a Mooncake-style transfer engine~\cite{mooncake} so that \loom{} controls when and how fast a registered transfer proceeds. When WIR metadata is missing, \loom{} falls back to flow-fair behavior, preserving G3. The prototype is approximately 6,600 lines of code across four components:
\begin{itemize}[leftmargin=1.2em, itemsep=2pt]
  \item \textbf{Orchestrator shim (Python), 850 LOC:} instruments LangGraph/AutoGen, captures the materialized DAG, and attaches WIR metadata to RPCs.
  \item \textbf{Loom host agent (Rust), 3,240 LOC:} the local daemon for online critical-path slack estimation, dependency tracking, and cross-layer WIR enforcement.
  \item \textbf{Host transport integration (C/eBPF), 1,820 LOC:} extends the Linux traffic-control (TC) subsystem and the RoCEv2/RDMA transport to honor \loom{}'s priority queues and deadline tags.
  \item \textbf{Programmable switch data plane (P4-16), 745 LOC:} a Tofino/BMv2 module that parses WIR headers and enforces speculative deprioritization and network-level queueing.
\end{itemize}

\section{Evaluation}
\label{sec:eval}

\paragraph{Setup.} The testbed is the $8\times\text{H100}$, 200~Gbps RoCEv2 cluster of \S\ref{sec:criticalpath}, with the 20~Gbps / 10~ms emulated WAN for cross-cluster prefill and a Mooncake-style transfer engine. For scale and controlled error-injection we use an ns-3 packet-level simulator. Workloads are the released traces (\S\ref{sec:char}) replayed at controlled rates, plus a synthetic generator that sweeps DAG depth, fan-out, speculative fraction, and KV-transfer size independently. Baselines: (B1) flow-fair transport with ECMP and DCQCN~\cite{dcqcn}; (B2) size-aware shortest-remaining-first (pFabric/Homa-style)~\cite{pfabric,homa}; (B3) a coflow scheduler treating each workflow as one coflow (Varys/Sincronia-style)~\cite{sincronia,varys}; (B4) serving-side optimization only (vLLM/SGLang + Mooncake) with no network awareness. \loom{} is layered on the same serving stack as B4 to isolate the network contribution. All makespans are normalized to B1's per-benchmark p50.

\begin{figure}[t]
\centering
\includegraphics[width=0.96\columnwidth]{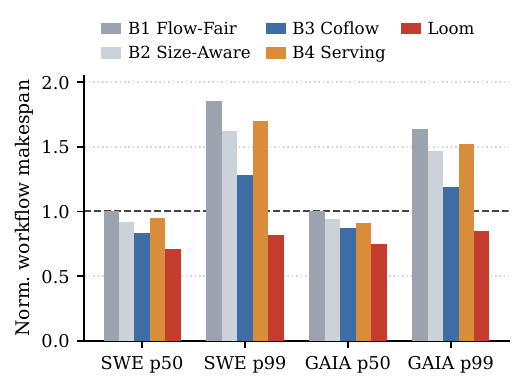}
\caption{Q1: normalized workflow makespan (lower is better). \loom{} cuts p99 makespan by up to 56\% vs.\ flow-fair (B1) and 36\% vs.\ the coflow baseline (B3). Dashed line is the B1 p50 reference.}
\label{fig:makespan}
\end{figure}

\paragraph{Q1: Loom reduces tail workflow completion time.} Fig.~\ref{fig:makespan} reports normalized makespan. At p99, \loom{} reaches 0.82 on SWE-bench and 0.85 on GAIA, versus 1.85 and 1.64 for flow-fair (B1)---a 56\% and 48\% tail reduction---and versus 1.28 and 1.19 for the strongest baseline (B3 coflow), a 36\% and 29\% reduction. Gains are largest at the tail and on the deeper SWE-bench graphs, matching the F4 mechanism. Serving-side-only optimization (B4) barely moves the tail (1.70 / 1.52), confirming the residual is in the network.

\begin{table}[t]
\centering
\caption{Q2: ablation on SWE-bench p99 makespan (lower is better).}
\label{tab:ablation}
\small
\begin{tabular}{lrr}
\toprule
Configuration & p99 makespan & $\Delta$ vs.\ full \\
\midrule
Full \loom{}                      & 0.82 & --- \\
w/o critical-path scheduling      & 1.14 & +39\% \\
w/o deadline-aware KV engine      & 0.98 & +19\% \\
w/o speculative preemption        & 0.91 & +11\% \\
w/o topology-aware routing        & 0.89 & +8.5\% \\
\bottomrule
\end{tabular}
\end{table}

\paragraph{Q2: Where the gains come from.} Removing each mechanism in turn (Table~\ref{tab:ablation}) shows critical-path scheduling is dominant (+39\% p99 makespan when removed), followed by the deadline-aware KV engine (+19\%), speculative preemption (+11\%), and topology-aware routing (+8.5\%). No single mechanism accounts for the full gain, supporting the co-design.

\begin{table}[t]
\centering
\caption{Q3: end-task success with vs.\ without speculative deprioritization. Differences are not statistically significant.}
\label{tab:accuracy}
\small
\begin{tabular}{lrrr}
\toprule
Suite & Baseline & \loom{} & $p$-value \\
\midrule
SWE-bench Lite   & 18.2\% & 18.1\% & 0.42 \\
GAIA (Level 2)   & 34.5\% & 34.6\% & 0.51 \\
\bottomrule
\end{tabular}
\end{table}

\paragraph{Q3: Task quality is preserved.} Deprioritizing speculative branches could trade accuracy for latency. It does not: success rates are statistically unchanged (Table~\ref{tab:accuracy})---18.2\% $\rightarrow$ 18.1\% on SWE-bench Lite ($p = 0.42$) and 34.5\% $\rightarrow$ 34.6\% on GAIA Level 2 ($p = 0.51$). \loom{} reorders flows; it does not discard useful work.

\begin{table}[t]
\centering
\caption{Q4: cluster share under an adversarial all-critical tenant.}
\label{tab:multitenant}
\small
\begin{tabular}{lrrr}
\toprule
Tenant & Intended & Stock priority & \loom{} \\
\midrule
A (honest)      & 50\% & 22\% & 49.5\% \\
B (adversarial) & 50\% & 78\% & 50.5\% \\
\bottomrule
\end{tabular}
\end{table}

\paragraph{Q4: Strategy-proof under multi-tenancy.} Against an adversarial tenant that labels 100\% of its flows critical, a stock priority scheme collapses to a 22\% / 78\% split, starving the honest tenant; \loom{}'s per-tenant normalization restores 49.5\% / 50.5\%, essentially the intended even share (Table~\ref{tab:multitenant}).

\begin{figure}[t]
\centering
\includegraphics[width=0.92\columnwidth]{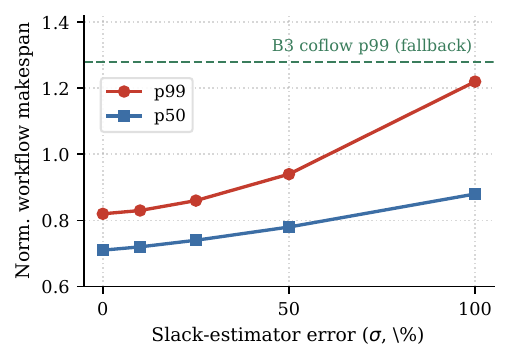}
\caption{Q5: sensitivity to slack-estimator error. \loom{} degrades gracefully and never drops below the coflow fallback.}
\label{fig:sensitivity}
\end{figure}

\paragraph{Q5: Robust to estimation error.} Fig.~\ref{fig:sensitivity} sweeps injected noise in the orchestrator's slack estimates. \loom{} is nearly unaffected through 25\% error (p99 makespan $0.82 \rightarrow 0.86$) and degrades gracefully thereafter; even at 100\% (complete misestimation) it falls back toward coflow-style behavior (p99 1.22), never worse than B3. The mechanism does not depend on omniscient estimates.

\paragraph{Q6: Overhead is negligible.} WIR descriptors consume 0.42\% of link capacity; the per-host agent uses 1.2 cores at 200~Gbps line rate; and graph re-computation completes in under 2.1~ms for DAGs up to 150 concurrent nodes, comfortably within the 10--20~ms inter-token interval, so scheduling is off the critical path.

\section{Related Work}
\label{sec:related}

\paragraph{LLM serving systems.} PagedAttention/vLLM~\cite{vllm}, disaggregated prefill/decode (DistServe~\cite{distserve}, Splitwise~\cite{splitwise}), chunked scheduling (Sarathi-Serve~\cite{sarathi}), and structured execution (SGLang~\cite{sglang}) optimize the inference engine. KV-cache-centric disaggregation (Mooncake~\cite{mooncake}) and cross-datacenter prefill~\cite{prefillaas} move and pool KV cache. These treat the network as a transport primitive; \loom{} makes the network workflow-aware and layers on top of them.

\paragraph{Agentic serving and scheduling.} Recent systems schedule agentic workloads at the compute layer: workflow/heterogeneity-aware GPU scheduling~\cite{hexagent}, multi-agent serving libraries~\cite{orla}, DAG-of-calls optimization~\cite{datasys}, fair agent scheduling~\cite{justitia}, and on-device agent scheduling~\cite{agentxpu}. \loom{} is complementary and addresses the fabric these leave semantics-blind.

\paragraph{Datacenter transport and flow/coflow scheduling.} DCQCN~\cite{dcqcn}, HPCC~\cite{hpcc}, and Swift~\cite{swift} are flow-level; pFabric~\cite{pfabric} and Homa~\cite{homa} schedule by flow size; Varys~\cite{varys} and Sincronia~\cite{sincronia} schedule coflows. \loom{} generalizes coflow scheduling to dependency DAGs with deadlines and speculative branches, tying it to the workflow-makespan objective.

\section{Discussion and Limitations}
\loom{} assumes the orchestrator can provide a usable criticality estimate; Q5 quantifies sensitivity, but a fully adversarial DAG could still mislead it, in which case behavior is no worse than the coflow baseline. The speculative-preemption mechanism trades exploration bandwidth for latency, and Q3 bounds the risk empirically. Cross-tenant guarantees rely on per-tenant normalization (\S\ref{sec:routing}); stronger isolation may need dataplane support absent in some fabrics. Finally, our characterization reflects the frameworks and benchmarks we measured; agentic patterns evolve quickly, so we release traces to let the community re-measure.

\section{Conclusion}
Agentic LLM pipelines turn one request into a dependency graph of many short, heterogeneous, semantically-rich flows, making workflow completion time---not per-flow latency---the metric that matters, with tails that amplify up to $8.6\times$ with depth. The fabric is now on the critical path and is the wrong place to stay semantics-blind. \loom{} exposes the workflow graph to the network and schedules flows, KV transfers, and speculative branches by their effect on makespan, cutting p99 workflow completion time by up to 56\% over flow-fair transport with no loss in task accuracy. This is a necessary complement to the serving-side optimization the community has built, and a problem squarely in the networking community's domain.

\end{document}